\documentclass[aps,prl,showpacs,notitlepage,singlecolumn,superscriptaddress,11pt,floatfix,nobibnotes]{revtex4-1}
\usepackage{amsmath,amssymb,amsfonts,stmaryrd,wasysym,graphicx,multirow,textcomp,subfigure}
\newcommand{\q}[1]{{\mathbf{q}}_{#1}}
\usepackage[utf8]{inputenc}
 \usepackage[titletoc,title]{appendix}
\usepackage[version=4]{mhchem}
\usepackage{subfigure}
\usepackage{listings}
\usepackage{siunitx}
\usepackage[english]{babel}
\usepackage{float}
\usepackage[colorlinks=true,citecolor=blue,urlcolor=blue]{hyperref}
\usepackage{bm}
\usepackage{mathtools, nccmath}
\usepackage{lipsum}
\usepackage{amsmath,amsfonts,amssymb,mathtools}
\usepackage{graphicx,float}
\usepackage[ruled,vlined]{algorithm2e}
\usepackage{algorithmic}
\usepackage{minted}
\usepackage{natbib}
\makeatother

\usepackage{pdfpages}
\makeatletter
\AtBeginDocument{\let\LS@rot\@undefined}
\makeatother
\begin{document}

%\title{Theory of charge density waves in the kagome metal \ce{LuNb6Sn6}}
%\title{Engineering of charge density waves in the bilayer kagome metal 166 compound}
%\title{Unveiling a Rich Charge Density Wave Landscape in bilayer kagome metals \ce{$A$Nb6$X$6}}
\title{Rich Charge Density Wave Landscape in the Kagome Metals \ce{$A$Nb6$X$6}}
%Sc 166 and Nb 166 comparison?
%\maketitle
%\vspace{-30pt} % Adjust the value as needed to reduce the space
%\begin{center}
%{Hojae Lim,$^{1}$ Kang Wang,$^{2}$ Bartomeu Monserrat,$^{2}$ and Sun-Woo Kim$^{2,\;\textcolor{red}{*}}$}
%{Hojae Lim,$^{1}$ et al. }
%\vspace{5pt}

%\emph{$^{1}$Cavendish Laboratory, University of Cambridge,\\ J. J. Thomson Avenue, Cambridge CB3 0HE, United Kingdom}\\
%\emph{$^{2}$Department of Materials Science and Metallurgy, University of Cambridge,\\ 27 Charles Babbage Road, Cambridge CB3 0FS, United Kingdom}\\

%% $^{\textcolor{red}{\dagger}}$ \textup{email: \href{mailto:bm418@cam.ac.uk}{bm418@cam.ac.uk}}
% $^{\textcolor{red}{*}}$ \textup{email: \href{mailto:swk38@cam.ac.uk}{swk38@cam.ac.uk}}\\
%\end{center}
%\date{\today}

\author{Hojae Lim}
\affiliation{Cavendish Laboratory, University of Cambridge, J. J. Thomson Avenue, Cambridge CB3 0HE, United Kingdom}
\affiliation{Department of Physics and Astronomy, Seoul National University, Seoul 08826, Republic of Korea}

\author{Kang Wang}
\affiliation{Department of Materials Science and Metallurgy, University of Cambridge, 27 Charles Babbage Road, Cambridge CB3 0FS, United Kingdom}

\author{Bartomeu Monserrat}
\affiliation{Department of Materials Science and Metallurgy, University of Cambridge, 27 Charles Babbage Road, Cambridge CB3 0FS, United Kingdom}

\author{Sun-Woo Kim}
\email{sunwookim@hanyang.ac.kr}
\affiliation{Department of Physics, Hanyang University, Seoul 04763, Republic of Korea}
\affiliation{Hanyang Institute for Quantum Science and Quantum Technology, Hanyang University, Seoul 04763, Republic of Korea}
\affiliation{Department of Materials Science and Metallurgy, University of Cambridge, 27 Charles Babbage Road, Cambridge CB3 0FS, United Kingdom}

\date{\today}
\maketitle

\section{Abstract}

Kagome lattices host multiple electronic and ionic instabilities arising from their unique geometry, providing an ideal platform to study competing quantum orders.
Here, we reveal a remarkably rich charge density wave (CDW) landscape in \ce{$A$Nb6$X$6} bilayer kagome metals, where $A$ is a rare-earth element and $X$ is a $p$-block element, through first-principles calculations. We identify four distinct CDW phases with wave vectors $\q{3}=(\frac{1}{3},\frac{1}{3},\frac{1}{3})$, $\q{2}=(\frac{1}{3},\frac{1}{3},\frac{1}{2})$, $\mathbf{L}=(\frac{1}{2},0,\frac{1}{2})$, and $\mathbf{M}=(\frac{1}{2},0,0)$. The $A$ site primarily controls out-of-plane CDW correlations, driving competition between the $\q{3}$ and $\q{2}$ phases, while the $X$ site modulates in-plane CDW correlations, giving rise to a variety of competing orders involving the $\q{3}$, $\q{2}$, $\mathbf{L}$, and $\mathbf{M}$ phases. Our results are in quantitative agreement with available experiments. Comprehensive phase diagrams illustrate the intricate competition among these CDW phases tuned by lattice parameters, providing structural and chemical guidelines for exploring competing CDW orders in the 166 family. These findings establish the \ce{$A$Nb6$X$6} material family as a versatile platform for exploring rich CDW competition and the resulting emergent many-body quantum phenomena.

\section{Introduction}
Kagome quantum materials have emerged as fertile platforms for exploring novel quantum phases of matter that arise from the intricate interplay between lattice geometry, band topology, and electronic correlations\,\cite{Yin2021,Neupert2022,Jiang_2022_kagome}. 
A variety of exotic quantum phases have been reported in these systems, including quantum spin liquids\,\cite{Yan_spinliquid,zhou_spinliquid}, charge density waves (CDWs)\,\cite{Oritz_2020_SC1,Tan_2021_CDW2,Zhao_2021_CDW3,Liang_2021_CDW4}, superconductivity\,\cite{Oritz_2020_SC1,Oritz_2021_SC2}, pair density waves\,\cite{Chen2021_PDW}, and electronic nematicity\,\cite{Nie2022_nematic}.
In particular, CDW states have attracted significant attention due to their unconventional properties associated with the breaking of time-reversal and rotational symmetries\,\cite{Jiang2021_CDW1,Nie2022_nematic,Kang_unconventional2,Mielke2022_unconventional3,chiral_transport_unconventional5,Asaba2024,Cha2026}, whose origins are considered to be tied to van Hove singularities near the Fermi level\,\cite{Wang_2013_competing, Kiesel_2013_uncoventional,Denner_unconventional4,Kim2023_unconventional7,Kee2024,Barman2024}.
These CDW states are well exemplified in the prototypical kagome metal \ce{$A$V3Sb5} ($A$=K, Rb, and Cs)\,\cite{ortiz_new_2019}, and growing evidence suggests that similar features are present in other kagome materials at low temperatures, such as \ce{ScV6Sn6}\,\cite{arachchige_charge_2022,Guguchia2023, Jiang2024,Farhang2025} and 
\ce{(La,Y,Ce)Ru3Si2}\,\cite{Mielke2025, Kral2025,Gerguri2026}, although their CDW distortion patterns and onset temperatures vary.

Among them, the bilayer kagome metal \ce{ScV6Sn6} stands out as a promising system for studying competing CDW instabilities arising from geometric frustration\,\cite{pokharel_frustrated_2023,cao_competing_2023,korshunov_softening_2023,tan_abundant_2023,Alvardo_2024}, which are crucial for understanding charge fluctuations in quantum materials\,\cite{Eduardo2014, Hayden2024}.
The high-temperature parent structure exhibits multiple CDW instabilities in its calculated phonon dispersion\,\cite{tan_abundant_2023,Wang2024}. Upon cooling, short-range CDW correlations with wave vector $\q{2}=(\frac{1}{3},\frac{1}{3},\frac{1}{2})$ are experimentally observed, and these are subsequently suppressed at lower temperatures by the condensation of a long-range CDW ground state with the wave vector $\q{3}=(\frac{1}{3},\frac{1}{3},\frac{1}{3})$\,\cite{cao_competing_2023,korshunov_softening_2023,pokharel_frustrated_2023}. Such thermally driven CDW phase transitions are attributed to anharmonic phonon-phonon interactions\,\cite{Wang2024}. The underlying charge correlations have been suggested to map onto a charge analog of the Ising model on a frustrated lattice\,\cite{Alvardo_2024}. Furthermore, electronic nematicity without translational symmetry breaking\,\cite{Jiang2024}, as well as indications of possible time-reversal symmetry breaking\,\cite{Guguchia2023}, have been reported in this compound, rendering \ce{ScV6Sn6} an ideal platform for investigating the interplay among charge fluctuations, nematicity, and time-reversal symmetry breaking in quantum materials.

Inspired by \ce{ScV6Sn6}, recent advances in materials synthesis have substantially expanded the chemical space of kagome materials in the \ce{$A$$M$6$X$6} family\,\cite{Ortiz_2025}, including the discovery of the 4$d$-based kagome metal \ce{LuNb6Sn6} as a new CDW compound\,\cite{Ortiz_2025,Yang_frustration,ingham2025theoryexcitonicorderkagome,lou2025orbitalselectivebandmodificationschargeordered,Pressure_LuNb6Sn6}. Experimental studies\,\cite{Ortiz_2025, Yang_frustration} show that \ce{LuNb6Sn6} hosts a $\mathbf{q}_3$ CDW ground state, preceded by short-range $\mathbf{q}_2$ correlations at higher temperatures, similar to \ce{ScV6Sn6}\,\cite{cao_competing_2023, korshunov_softening_2023, pokharel_frustrated_2023}. Despite the chemical richness and structural diversity of the \ce{$A$$M$6$X$6} family, CDW order has been experimentally observed in only two such compounds. This striking scarcity underscores our limited understanding of the material-specific factors that stabilize CDW order. More broadly, it highlights how little is known about how competing CDW instabilities emerge, compete, and can be tuned across different members of the family.

In this work, we address this gap by constructing comprehensive CDW phase diagrams across the \ce{$A$Nb6$X$6} kagome family using first-principles calculations, where $A$ is a rare-earth element and $X$ is a $p$-block element. We uncover four distinct CDW orders, including the previously observed $\mathbf{q}_2$ and $\mathbf{q}_3$ orders, together with the $\mathbf{L}=(\frac{1}{2},0,\frac{1}{2})$ and $\mathbf{M}=(\frac{1}{2},0,0)$ orders, newly stabilized as ground states in the phase diagrams (Fig.\,\ref{fig:structure+stripphase}). These orders compete as lattice parameters vary, giving rise to a remarkably rich CDW landscape.
Our analysis further elucidates systematic structural trends correlated with $\mathbf{q}_2$ and $\mathbf{q}_3$ CDW instabilities for $A$-site substitutions, in excellent quantitative agreement with experiments. Meanwhile, $X$-site substitutions stabilize additional $\mathbf{L}$ and $\mathbf{M}$ orders, highlighting the critical role of chemical variation adjacent to the Nb kagome layers in shaping in-plane CDW correlations and promoting additional instabilities.
Overall, our work demonstrates the diversity and tunability of competing CDW phases in the \ce{$A$Nb6$X$6} kagome family, offering promising platforms to explore lattice-frustration-driven CDW competition and its connection to emergent quantum phenomena.

\section{Results and discussion}

\begin{figure}[ht]
    \centering
    \includegraphics[width=1\textwidth]{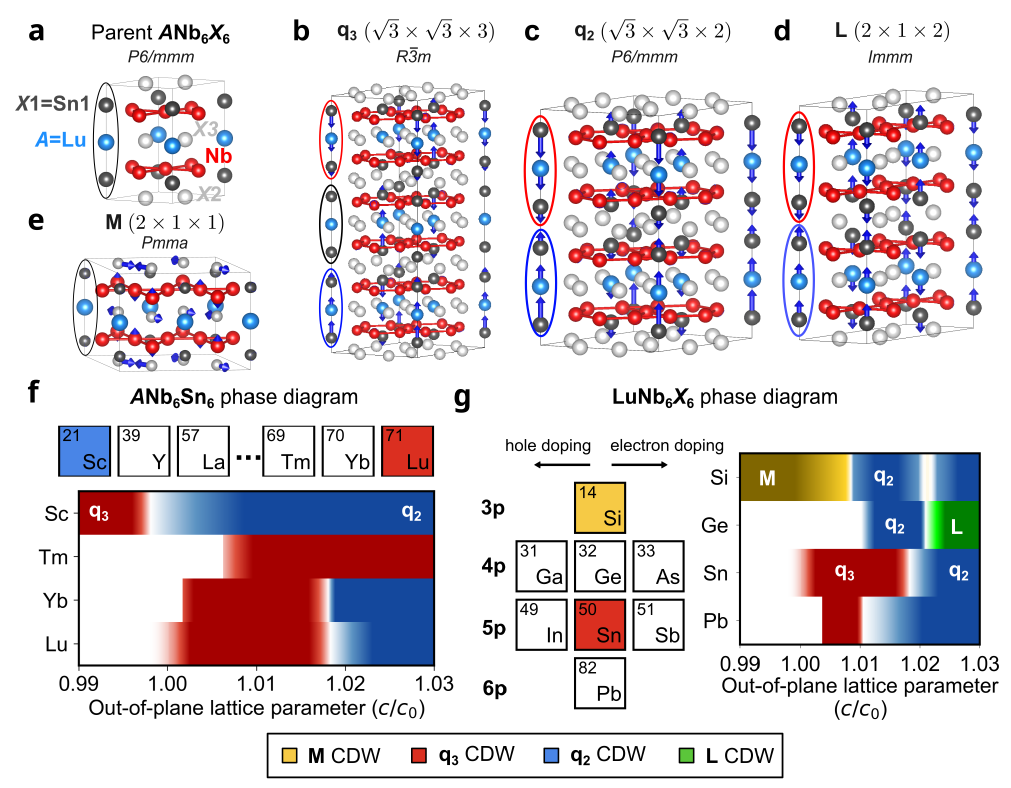}
    \caption{ \textbf{Charge density wave (CDW) landscape in the \ce{$A$Nb6$X$6} family.}
    (\textbf{a}) Crystal structure of the parent \ce{$A$Nb6$X$6}. The trimer structural unit, composed of $X1$-$A$-$X1$ atoms, is highlighted by an oval. Here, $A$ denotes a rare-earth atom such as Lu, and $X$ represents a $p$-block element such as Sn. 
    (\textbf{b})-(\textbf{e}) CDW displacement patterns (arrows) for the (\textbf{b}) $\mathbf{q}_{3} \left(\sqrt{3}\times\sqrt{3}\times3 \right)$, (\textbf{c}) $\mathbf{q}_{2} \left(\sqrt{3}\times\sqrt{3}\times2\right)$, (\textbf{d}) $\mathbf{L} \left(2\times1\times2\right)$, and (\textbf{e}) $\mathbf{M} \left(2\times1\times1\right)$ orders. The parentheses indicate the corresponding real-space supercell periodicities. Trimers exhibiting distinct displacement patterns are marked by colored ovals.
    The corresponding space groups are indicated above each structure.
    (\textbf{f}) $A$-site CDW phase diagram of \ce{$A$Nb6Sn6}. Boxes indicate the equilibrium ground state at the optimized lattice parameters for each rare-earth element $A$, with colors denoting distinct CDW orders. For compounds exhibiting CDW order, phase diagrams are plotted as a function of the out-of-plane lattice parameter $c$, with colors indicating regions where different CDW orders are stabilized.
    (\textbf{g}) $X$-site CDW phase diagram of \ce{LuNb6$X$6}. Boxes indicate the equilibrium ground state for each $X$ element. Only group-14 elements stabilize CDW order, and their corresponding phase diagrams are shown.
    In both (\textbf{f}) and (\textbf{g}), the in-plane lattice constant is fixed to the optimized value of the parent structure, $a_0$, except for Ge, where $a = 1.05a_0$ is used to highlight the phase competition along the out-of-plane lattice parameter.   
    }    \label{fig:structure+stripphase} 
\end{figure}

The high-temperature parent structure of the bilayer kagome compounds \ce{$A$Nb6$X$6} crystallizes in the hexagonal space group $P6/mmm$, with a unit cell containing one rare-earth atom \ce{$A$} (Wyckoff position 1$a$), six symmetry-equivalent \ce{Nb} atoms ($6i$) and three pairs of nonequivalent \ce{$X$} atoms, labeled as $X$1 ($2e$), $X$2 ($2d$), and $X$3 ($2c$), as shown in Fig.\,\ref{fig:structure+stripphase}\textbf{a}. The crystal structure consists of two Nb kagome layers, each closely adjacent to an $X1$ triangular layer in a staggered arrangement, along with an $A$-$X3$ triangular layer and an $X2$ honeycomb layer. Chemically diverse compounds with this structure have been synthesized, including \ce{ScV6Sn6}, the first known CDW material in this kagome family\,\cite{arachchige_charge_2022}, with partial or complete substitution at the Sc site explored\,\cite{pokharel_frustrated_2023,meier_tiny_2023}. More recently, Nb-based kagome compounds \ce{$A$Nb6Sn6} have been synthesized, with \ce{LuNb6Sn6} identified as a CDW material\,\cite{Ortiz_2025}, while compounds with other $X$ elements have not yet been experimentally realized. Here, we focus on the newly synthesized CDW material \ce{LuNb6Sn6} and the broader \ce{$A$Nb6$X$6} family, investigating substitutions at the $A$ and $X$ sites toward a comprehensive understanding of CDW states across this kagome family.

Across the \ce{$A$Nb6$X$6} family, four CDW phases with wave vectors $\mathbf{q}_2$, $\mathbf{q}_3$, $\mathbf{L}$ and $\mathbf{M}$ are stabilized, each distinguished by its characteristic atomic displacement pattern (Figs.\,\ref{fig:structure+stripphase}\textbf{b}–\textbf{e}). A central structural motif in the $\mathbf{q}_3$, $\mathbf{q}_2$, and $\mathbf{L}$ orders is the out-of-plane $X1$–$A$–$X1$ trimer unit (highlighted as ovals in Figs.\,\ref{fig:structure+stripphase}\textbf{a}–\textbf{d}). Within each trimer, the three atoms move collectively as a single entity along the $c$ direction, either shifting upward, downward, or remaining nearly stationary. 
Such collective out-of-plane trimer displacements are closely related to the steric rattling mechanism proposed for the $A$V$_6$Sn$_6$ family\,\cite{meier_tiny_2023}, in which the $A$-site ionic size governs the trimer rattling instability.
Along the $c$ direction, the trimer displacements form either an up–down $\times2$ modulation for the $\mathbf{q}_2$ and $\mathbf{L}$ orders or an up–stationary–down $\times3$ modulation for the $\mathbf{q}_3$ order. The relative in-plane arrangement of these trimer displacements then determines the full three-dimensional CDW structures of the $\mathbf{q}_3$, $\mathbf{q}_2$, and $\mathbf{L}$ orders, corresponding to real-space periodicities of $\sqrt{3}\times\sqrt{3}\times3$ ($R\bar3m$), $\sqrt{3}\times\sqrt{3}\times2$ ($P6/mmm$), and $2\times1\times2$ ($Immm$), respectively. In contrast, the newly identified $\mathbf{M}$ order exhibits a distinct $2\times1\times1$ distortion pattern in the $Pmma$ space group (Fig.\,\ref{fig:structure+stripphase}\textbf{e}). The trimer units remain undistorted, while in-plane displacements of the $X2$ and $X3$ atoms, along with small out-of-plane Nb displacements, dominate the structural modulation, indicating a stronger contribution from in-plane CDW correlations.

A central finding of this work is the rich competition among these CDW orders across lattice-parameter space, as summarized in the phase diagrams in Figs.\,\ref{fig:structure+stripphase}\textbf{f} and \ref{fig:structure+stripphase}\textbf{g}. We construct these phase diagrams by systematically varying either the $A$ or $X$ site within \ce{$A$Nb6$X$6}. For the $A$-site series \ce{$A$Nb6Sn6}, including all rare-earth elements (lanthanides, Y, and Sc), Sc and Lu energetically favor CDW ground states at equilibrium, corresponding to the $\mathbf{q}_2$ and $\mathbf{q}_3$ orders, respectively. Notably, Yb and Tm also develop $\mathbf{q}_3$ CDW upon slight lattice expansion ($\lesssim$ 0.5\% in $c$). These compounds exhibit a common and systematic trend: the $\mathbf{q}_3$ phase is favored at smaller $c$, while the $\mathbf{q}_2$ phase becomes stable at larger $c$, a behavior discussed in detail below. In contrast, the $X$-site series \ce{LuNb6$X$6} displays a much richer CDW phenomenology. At equilibrium, Si stabilizes an $\mathbf{M}$ CDW ground state. Different isovalent substitutions lead to distinct competing phases, with Si showing competition between $\mathbf{M}$ and $\mathbf{q}_2$ orders, Ge between $\mathbf{q}_2$ and $\mathbf{L}$ orders, and Sn or Pb between $\mathbf{q}_2$ and $\mathbf{q}_3$ orders. Substitution with group-13 or group-15 elements completely suppresses CDW order.  

%%%CDW instabilitiees in the A-site series

\begin{figure}[h]
   \centering
   \includegraphics[clip,width=0.95\textwidth]{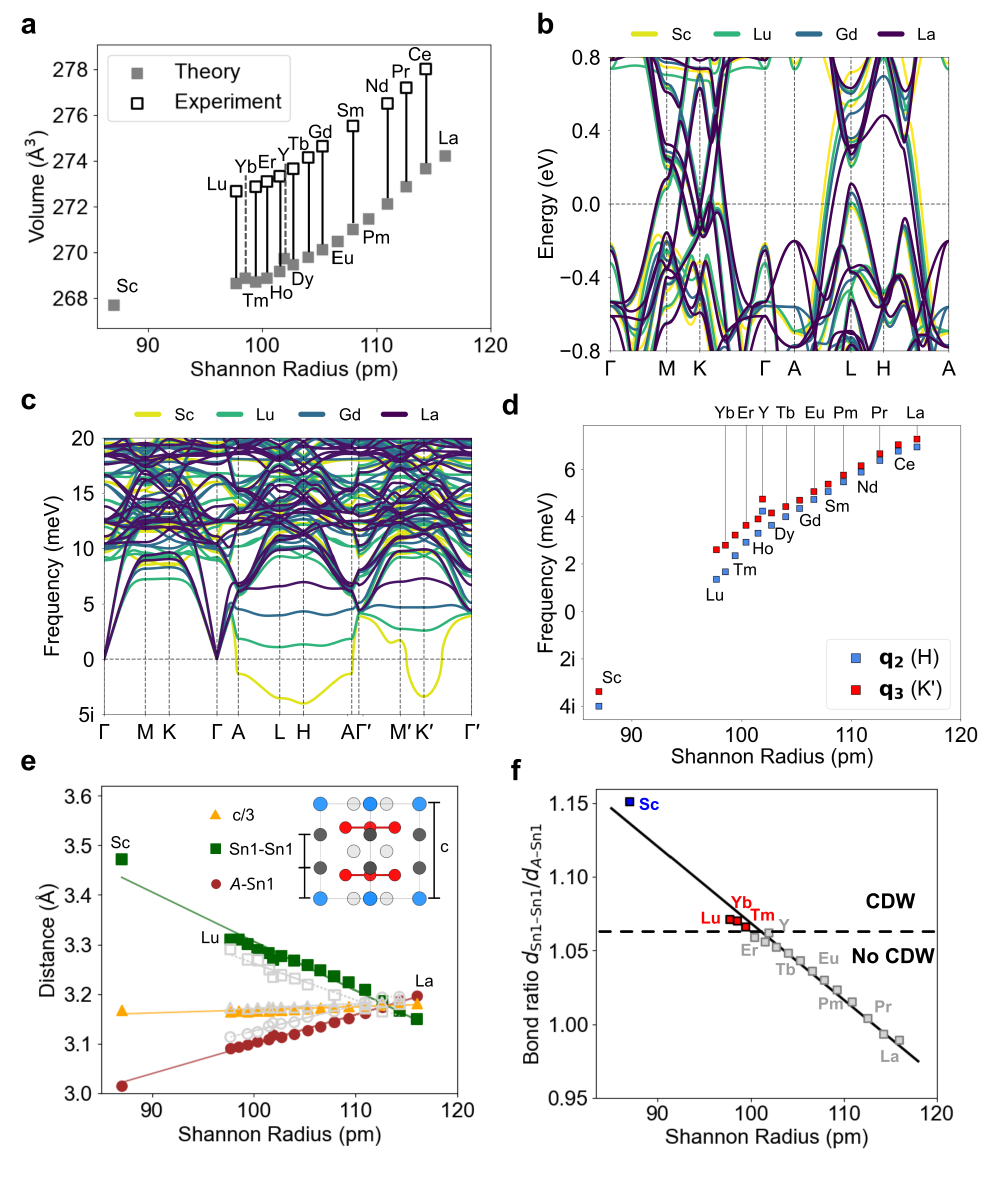}
   \vspace{-30pt}
   \caption{ \textbf{Structural trends and CDW instabilities in the $A$-site \ce{$A$Nb6Sn6} series.}
    (\textbf{a}) Volume of the parent structure as a function of Shannon ionic radius for all rare-earth elements $A$ in \ce{$A$Nb6Sn6}. Experimental data at 300\,K are taken from Ref.\,\cite{Ortiz_2025}.
    (\textbf{b}) Electronic band structures of representative rare-earth elements ($A=$ Sc, Lu, Gd, and La).
    (\textbf{c}) Corresponding harmonic phonon dispersions. Prime symbols denote high-symmetry points on the $q_z=\frac{1}{3}$ plane.
    (\textbf{d}) Lowest phonon frequencies at the $\mathbf{q}_{2}$ (H) and $\mathbf{q}_{3}$ (K$^\prime$) points for all rare-earth elements.
    (\textbf{e}) Sn1–Sn1 and $A$–Sn1 bond lengths as a function of Shannon radius. The inset illustrates the corresponding bonds. Experimental data at 100\,K (gray) are taken from Ref.\,\cite{Ortiz_2025}.
    (\textbf{f}) Ratio of bond lengths, $d_{\text{Sn1}\text{--}\text{Sn1}}$/$d_{A\text{--}\text{Sn1}}$. The horizontal line marks the onset of CDW order. Red and blue colors indicate the $\mathbf{q}_{3}$ and $\mathbf{q}_{2}$ CDW orders, respectively.
    }
   \label{fig:asiteplots} 
\end{figure}

To elucidate the structural origin of the systematic CDW trends in the $A$-site series, we analyze static and dynamical lattice properties across \ce{$A$Nb6Sn6} (Fig.\,\ref{fig:asiteplots}). 
We first validate our computational framework by comparing the calculated structural parameters with available experimental data. 
As shown in Fig.\,\ref{fig:asiteplots}\textbf{a}, the unit-cell volume exhibits an overall decreasing trend with decreasing Shannon ionic radius of the rare-earth element, consistent with the expected ionic contraction from La to Sc.
Notably, the slope of the volume–radius relation is nearly identical in theory and experiment, despite a constant offset in the absolute volumes, which are underestimated in theory by approximately 4.3\,\AA$^3$. 
This offset can be partly rationalized by the absence of thermal expansion effects in the theoretical calculations, whereas the experimental measurements are obtained at room temperature\,\cite{Ortiz_2025}.
The quantitative agreement in the relative volume evolution demonstrates that our calculations reliably capture the structural changes induced by the $A$-site substitution. This level of agreement further supports the predictive capability of our approach for lattice properties and the resulting phonon instabilities that govern CDW formation across the broader \ce{$A$Nb6$X$6} kagome family.

Electronic band structures exhibit nearly identical kagome-derived dispersions across different $A$ elements, with only minor variations in bandwidth and overall energy alignment (Fig.\,\ref{fig:asiteplots}\textbf{b}; see also Supplementary Fig.\,S1). In particular, the characteristic kagome features—including the van Hove singularities near the Fermi level—remain unchanged upon $A$-site substitution. This robustness reflects the large spatial separation between the $A$ site and the Nb kagome planes, such that the in-plane kagome electronic structure is only weakly perturbed. Instead, the primary evolution occurs in the $A$- and Sn1-derived states, where the total density of states (DOS) exhibits a rigid downward shift as the Shannon ionic radius decreases, while preserving the overall DOS peak structure (see Supplementary Fig.\,S2).

The calculated phonon dispersions for varying $A$-site ions exhibit systematic softening of the lowest phonon branch across the whole Brillouin zone (Fig.\,\ref{fig:asiteplots}\textbf{c}; see also Supplementary Fig.\,S3).
The most prominent softening occurs on the $q_z=\frac{1}{2}$ and $\frac{1}{3}$ planes, represented by the H and K$^\prime$ points corresponding to the $\mathbf{q}_2$ and $\mathbf{q}_3$ wave vectors. Tracking the lowest phonon frequencies at these momenta across the $A$ series (Fig.\,\ref{fig:asiteplots}\textbf{d}) shows systematic softening as the Shannon ionic radius decreases, indicating the evolution of CDW instabilities. In particular, the $\mathbf{q}_2$ mode becomes imaginary first, followed by the $\mathbf{q}_3$ mode. \ce{ScNb6Sn6} exhibits imaginary frequencies for both modes, leading to the stabilization of both $\mathbf{q}_2$ and $\mathbf{q}_3$ CDW orders. The $\mathbf{q}_2$ phase is the ground state, stabilized by $-6.46$\,meV/f.u. relative to the pristine structure. For \ce{LuNb6Sn6}, the $\mathbf{q}_3$ CDW is the ground state, stabilized by $-1.11$\,meV/f.u., despite the positive soft-mode frequency at the K$^\prime$ point (Fig.\,\ref{fig:asiteplots}\textbf{c}). The $\mathbf q_3$ CDW ground state has been experimentally observed\,\cite{Ortiz_2025}, and the CDW transition has been identified as first-order\,\cite{Ortiz_2025,Beekmann2026}. In the conventional soft-mode picture of a second-order transition, the relevant phonon frequency approaches zero at the transition. In contrast, a first-order transition can occur while the pristine phase remains locally stable against infinitesimal atomic displacements, even when a finite-distortion CDW structure is energetically favored. Thus, the positive harmonic phonon frequency at the K$'$ point does not necessarily contradict the energetic stabilization of the $\mathbf q_3$ CDW structure. However, determining the order of the CDW transition from our zero-temperature calculations is beyond the scope of the present work.

We further note that the soft-mode frequencies are highly sensitive to the lattice parameters, particularly the out-of-plane lattice parameter $c$. The phonon dispersions are computed at the pristine lattice parameter $c_0$ for consistent comparison across the $A$-site series, which is slightly smaller than the fully relaxed value ($\sim 1.002c_0$) of the $\mathbf q_3$ CDW structure. Increasing $c$ can drive the soft mode at the K$'$ point from a positive to an imaginary frequency (see Supplementary Fig.\,S4 for the strong dependence of the soft-mode frequency on $c$). 
Therefore, while the systematic evolution of soft phonon frequencies provides a useful indicator of proximity to CDW order, careful total-energy calculations at fully relaxed structures are required to determine whether a CDW phase is stabilized as the true ground state. Within this picture, \ce{YbNb6Sn6} and \ce{TmNb6Sn6} lie close to the instability threshold and are predicted to develop CDW phases under small lattice expansion, as shown in Fig.\,\ref{fig:structure+stripphase}\textbf{f}.

Having established the systematic evolution of CDW instabilities, we next introduce a simple structural descriptor that provides a criterion for CDW formation. As shown in Fig.\,\ref{fig:asiteplots}\textbf{e}, the bond lengths Sn1–Sn1 and $A$–Sn1 along the out-of-plane trimers exhibit opposite trends with Shannon ionic radius: the former decreases while the latter increases. Despite these opposite trends, both bond lengths vary nearly linearly with the ionic radius, in excellent quantitative agreement with experimental data. A similar behavior was reported in \ce{$A$V6Sn6}\,\cite{meier_tiny_2023}, where it was attributed to flexible Sn1-Sn1 bonds that are compressed while the overall lattice expands. We define the structural descriptor as the bond-length ratio $d_{\text{Sn1–Sn1}}$/$d_{A\text{–Sn1}}$ (Fig.\,\ref{fig:asiteplots}\textbf{f}). This ratio varies linearly with ionic radius and exhibits a clear threshold value of $\sim1.06$, above which CDW order emerges. Elements at the $A$ site, such as Sc, Lu, Tm, and Yb, exceed this threshold and lie within or near the CDW region, although Tm and Yb require relatively small out-of-plane lattice expansions of about 0.5\% and 0.1\%, respectively, to stabilize the CDW order. Physically, a larger bond ratio facilitates the out-of-plane Sn1–$A$–Sn1 trimer distortion that underlies the $\mathbf{q}_2$ and $\mathbf{q}_3$ orders, thereby providing a structural origin for the CDW instability patterns. 

\begin{figure}[b]
   \centering
   \includegraphics[clip,width=1\textwidth]{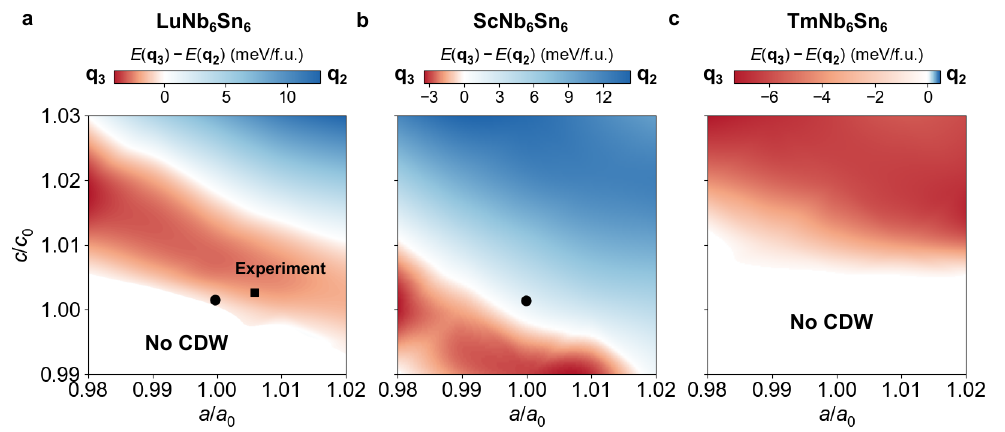}
   \caption{\textbf{Representative $A$-site CDW phase diagrams of \ce{$A$Nb6Sn6}.} (\textbf{a})--(\textbf{c}) Phase diagrams in lattice-parameter space for (\textbf{a}) \ce{LuNb6Sn6}, (\textbf{b}) \ce{ScNb6Sn6}, and (\textbf{c}) \ce{TmNb6Sn6}. The color bar represents the total-energy difference between the $\mathbf{q}_2$ and $\mathbf{q}_3$ CDW structures. Positive (blue) and negative (red) values indicate that the $\mathbf{q}_2$ and $\mathbf{q}_3$ phases are energetically favored, respectively. Regions without CDW order are depicted in white. $a_0$ and $c_0$ denote the optimized in-plane and out-of-plane lattice parameters of the parent structure. Dots in (\textbf{a}) and (\textbf{b}) mark the optimized lattice parameters of the equilibrium CDW ground states, $\mathbf{q}_3$ for \ce{LuNb6Sn6} and $\mathbf{q}_2$ for \ce{ScNb6Sn6}, whose $c$ values are larger than $c_0$. In (\textbf{a}), the experimental lattice parameters \cite{Ortiz_2025} are marked by a square. 
   }
   \label{fig:asitephasediagrams} 
\end{figure}

We now turn to the phase diagrams in lattice-parameter space to examine the competing CDW landscape in the $A$-site series (Fig.\,\ref{fig:asitephasediagrams}).
Representative examples for $A=$ Sc, Lu, and Tm illustrate three distinct regimes at equilibrium: Sc and Lu host $\mathbf{q}_2$ and $\mathbf{q}_3$ CDW ground states, respectively, whereas Tm remains in the pristine state without CDW order, in agreement with available experiments for Lu and Tm \cite{Ortiz_2025}. Across the $A$-site series, CDW order is found only for Sc, Lu, Tm, and Yb (see Supplementary Fig.\,S5 for the phase diagram of Yb), with the CDW state stabilized when the out-of-plane lattice parameter $c$ exceeds a critical value at a given in-plane lattice parameter $a$. Within the CDW region, a competition between the $\mathbf{q}_2$ and $\mathbf{q}_3$ phases consistently appears: $\mathbf{q}_3$ is stabilized at relatively small $c$, whereas increasing $c$ favors $\mathbf{q}_2$. This behavior is similar to that reported in \ce{ScV6Sn6} \cite{Wang2024}, where increased interlayer spacing facilitates the larger collective trimer distortions associated with the $\mathbf{q}_2$ phase. Compared to \ce{ScV6Sn6}, however, the Nb compounds exhibit a stronger dependence on the in-plane lattice parameter $a$, as evidenced by the finite slope of the $\mathbf{q}_2$–$\mathbf{q}_3$ phase boundary. 
%%% analysis or discussion why "a" also plays a role?
Overall, the CDW phase diagrams share the same qualitative features across the $A$-site series, while the $A$ cation controls where each compound lies within this common phase diagram, providing a practical route to engineer CDW states in this material family.

\begin{figure}[htbp]
   \centering
   \includegraphics[clip,width=0.95\textwidth]{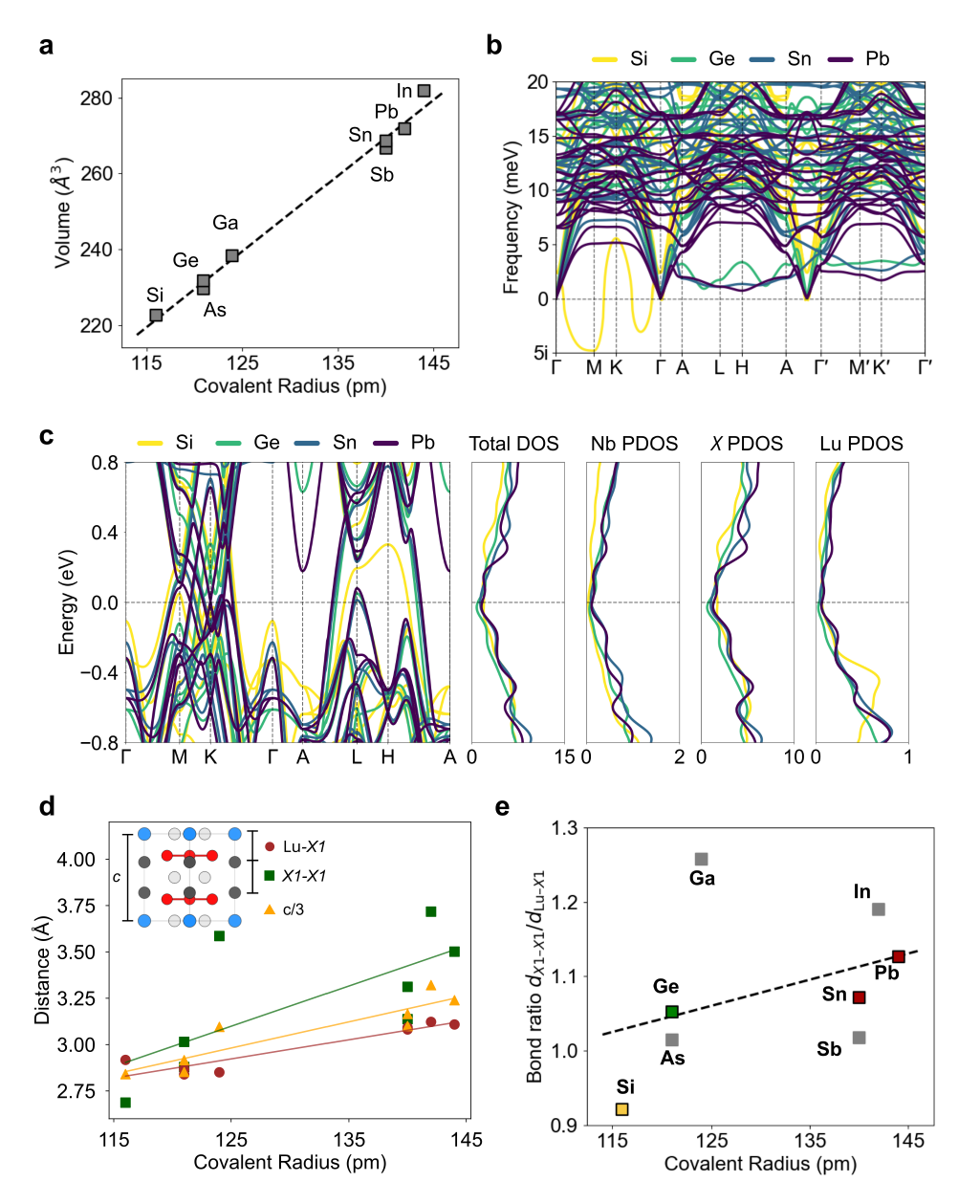}
    \caption{ \textbf{Structural trends and CDW instabilities in the $X$-site \ce{LuNb6$X$6} series.}
    (\textbf{a}) Volume of the parent structure as a function of covalent radius for $X$ elements in \ce{LuNb6$X$6}. 
   (\textbf{b}) Harmonic phonon dispersions for isovalent group-14 substitutions.
    (\textbf{c}) Corresponding band structures with total and atom-projected DOS.
    (\textbf{d}) $X1$--$X1$ and Lu--$X1$ bond lengths as a function of covalent radius.
    (\textbf{e}) Ratio of bond lengths, $d_{X1\text{--}X1}$/$d_{\text{Lu}\text{--}X1}$. Group-14 substitutions exhibit CDW phases, whereas group-13 and group-15 substitutions do not.
    }
   \label{fig:xsiteplots} 
\end{figure}

We next explore chemical variation on the $X$ site in \ce{LuNb6$X$6}, which reveals a qualitatively richer CDW phenomenology than the $A$-site series. We consider isovalent group-14 substitutions (Si, Ge, Sn, Pb), as well as group-13 (Ga, In) and group-15 (As, Sb) substitutions, to examine both chemical-size and electronic doping effects. As shown in Fig.\,~\ref{fig:xsiteplots}\textbf{a}, optimized volumes scale linearly with the covalent radius of the substituted element $X$, which serves as a natural chemical-size metric analogous to the Shannon ionic radius used for the $A$-site series. This linear trend confirms that chemical size remains a primary control parameter governing the lattice volume and associated structural properties.

\begin{figure}[t]
   \centering
   \includegraphics[clip,width=1\textwidth]{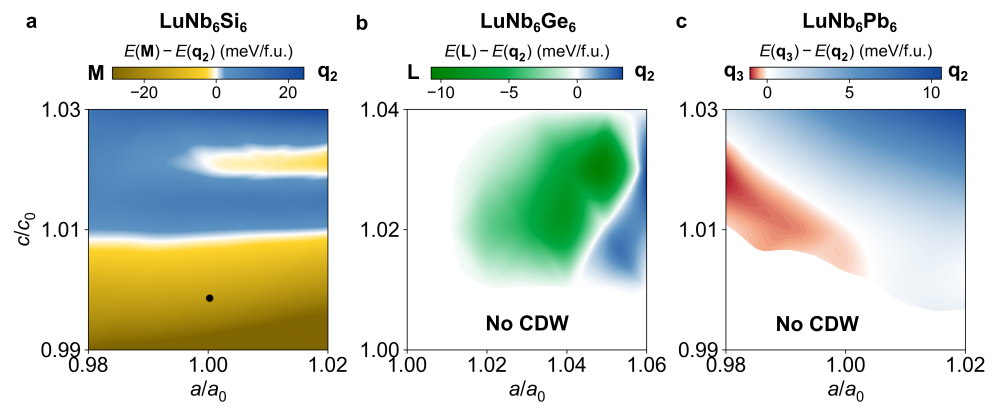}
   \caption{ \textbf{Representative $X$-site CDW phase diagrams of \ce{LuNb6$X$6}}. (\textbf{a})-(\textbf{c}) Phase diagrams in lattice-parameter space for  (\textbf{a}) \ce{LuNb6Si6}, (\textbf{b}) \ce{LuNb6Ge6}, and (\textbf{c}) \ce{LuNb6Pb6}. The color bar represents the total-energy difference between competing CDW structures. Yellow, green, blue, and red regions correspond to the \textbf{M}, \textbf{L}, $\mathbf{q}_2$, and $\mathbf{q}_3$ CDW states, respectively. Regions without CDW order are indicated in white. The dot in (\textbf{a}) marks the optimized lattice parameters of the equilibrium \textbf{M} CDW ground state, whose $c$ value is slightly smaller than $c_0$.
    }
   \label{fig:xsitephasediagrams} 
\end{figure}

For the isovalent substitutions, the electronic structures of the group-14 compounds remain broadly similar, with robust kagome-derived band features such as van Hove singularities near the Fermi level (Fig.\,\ref{fig:xsiteplots}\textbf{c}), consistent with the isovalent nature of the substitution. The corresponding phonon dispersions in Fig.\,\ref{fig:xsiteplots}\textbf{b} exhibit soft modes in the lowest phonon branch across the whole Brillouin zone for $X$ = Ge, Sn, and Pb, similar to those in the $A$-site series. In contrast, Si shows suppression of the soft modes along the $q_z=\frac{1}{2}$ and $\frac{1}{3}$ planes, while retaining pronounced soft modes at $q_z=0$ with an imaginary frequency at the M point, associated with a primarily in-plane CDW distortion  (Fig.\,\ref{fig:structure+stripphase}\textbf{e}). Total energy calculations reveal that Si and Sn stabilize \textbf{M} and $\mathbf{q}_3$ CDW ground states, respectively, while Ge and Pb exhibit CDW phases upon tuning the lattice parameters, which will be characterized in detail in the phase diagrams presented in Fig.\,\ref{fig:xsitephasediagrams}.

We also compare the electronic structures and corresponding phonon dispersions for group-13 and group-15 elements (see Supplementary Figures~S6 and S7). In these cases, the substitutions modify the electronic structures by effectively introducing electron or hole doping, while largely preserving the kagome-derived band features such as van Hove singularities and flat bands.
Despite the persistence of these kagome features, these substitutions lead to a complete suppression of the soft phonon modes and an absence of CDW order. This suggests that the CDW instability is highly sensitive to electron filling and the associated structural changes, as discussed below.

In contrast to the $A$-site series, where a simple trimer-related bond ratio serves as an effective descriptor of CDW formation, the analogous bond-ratio analysis for the $X$-site series shows no systematic correlation with CDW order. Both the $X1$--$X1$ and Lu--$X1$ bond lengths show a general increase with covalent radius (Fig.\,\ref{fig:xsiteplots}\textbf{d}), resulting in an overall increase in the bond ratio $d_{X1\text{--}X1}/d_{\mathrm{Lu}\text{--}X1}$ across the $X$-site series (Fig.\,\ref{fig:xsiteplots}\textbf{e}). Compared to the $A$ ion, which primarily tunes the lattice spacing of $X1$--$A$--$X1$ trimers through chemical pressure while leaving the Nb kagome planes largely intact, the $X$ atoms are located adjacent to the Nb layers and directly participate in the local bonding environment. These local chemical effects can influence CDW stability even under isovalent substitution, while heterovalent substitution additionally changes electron filling. Notably, $X$ = Ge and As (and likewise Sn and Sb) have nearly identical covalent radii but differ in their trimer bond-length ratios and CDW behavior. CDW phases can be stabilized in the Ge and Sn compounds, whereas CDW order is completely suppressed in their As and Sb counterparts. The bond-length ratio does not capture the full influence of local chemistry or the additional electronic contribution associated with changes in filling, limiting its applicability as a geometric descriptor of CDW formation across the full $X$-site series. This in turn reflects the broader range of chemical and electronic effects that give rise to a more diverse set of competing CDW instabilities and ground states.

To clarify the nature of the competing CDW instabilities in the $X$-site series, we construct phase diagrams in lattice-parameter space (Fig.\,\ref{fig:xsitephasediagrams}). At equilibrium, $X=$ Si and Sn exhibit the \textbf{M} and $\mathbf{q}_3$ CDW ground states, respectively (see Fig.\,\ref{fig:asitephasediagrams}\textbf{a} for the Sn case), while Ge and Pb remain in the non-CDW parent structure.
For LuNb$_6$Si$_6$, the $\mathbf M$ CDW becomes more energetically stabilized as $c$ decreases, in stark contrast to other CDW orders, which are suppressed at small $c$, highlighting the distinct nature of the \textbf{M} CDW instability (Fig.\,\ref{fig:xsitephasediagrams}\textbf{a}). 
As $c$ increases, the $\mathbf q_2$ CDW generally becomes energetically preferred. Interestingly, a narrow region favoring the $\mathbf M$ CDW reemerges at larger $c$ for expanded in-plane lattice parameters $a$, although this secondary feature is not reproduced in the PBE calculations (see Supplementary Fig.\,S11). While the main phase boundary between the $\mathbf M$ and $\mathbf q_2$ CDW phases remains nearly horizontal, indicating the important role of the out-of-plane lattice parameter $c$, the additional $\mathbf M$-favored region suggests a sensitivity to the in-plane lattice parameter $a$. Given that the $\mathbf M$ CDW primarily involves in-plane displacements of the Si2 and Si3 atoms (Fig.\,1\textbf{e}), these results suggest that the associated in-plane CDW correlations can be tuned through both in-plane and out-of-plane lattice parameters.
For \ce{LuNb6Ge6}, the \textbf{L} CDW develops at lattice parameters larger than about $1.02a_0$ and $1.01c_0$, and competes with the $\mathbf{q}_2$ CDW at larger $a$. Interestingly, the phase boundary here is highly vertical, clearly showing the dominant role of in-plane correlations in the competition. For \ce{LuNb6Pb6}, the phase diagram is similar to that of \ce{LuNb6Sn6}, but exhibits a distinct feature: at larger $a$, the $\mathbf{q}_3$ CDW suddenly disappears, again suggesting the critical role of the in-plane lattice parameter. Overall, these results highlight the intriguing interplay between out-of-plane and in-plane lattice parameters in shaping CDW instabilities and their competition. 

Although the phase diagrams presented here are based on static DFT total energies at 0\,K, temperature can influence the competition between CDW orders through both thermal expansion and vibrational contributions. First, thermal expansion increases the lattice parameters upon heating. Experimentally, LuNb$_6$Sn$_6$ exhibits overall lattice-parameter changes of approximately 0.16\% in $a$ and 0.11\% in $c$ between low temperatures and 300 K\,\cite{Ortiz_2025}. Such thermal expansion can shift the system toward larger $a$ and $c$ in our calculated phase diagrams. For example, in LuNb$_6$Sn$_6$, increasing $a$ and $c$ favors the $\mathbf q_2$ CDW over the $\mathbf q_3$ CDW (Fig.\,\ref{fig:asitephasediagrams}\textbf{a}). However, given the relatively small lattice-parameter changes, a transition between these CDW phases would depend on their proximity to the phase boundary.

Beyond thermal expansion, temperature-dependent vibrational free-energy contributions, including ionic zero-point energy, vibrational entropy, and anharmonic effects, may also influence the relative stability of competing phases. These contributions are not included in our static-lattice calculations on the Born-Oppenheimer energy surface and may shift the phase boundaries, particularly when the energy differences between competing phases are small. At elevated temperatures, vibrational free-energy contributions may additionally favor the high-symmetry pristine phase\,\cite{Wang2024}. A quantitative prediction of temperature-driven CDW transitions would require temperature-dependent free-energy calculations incorporating these effects, which we leave for future work.

\begin{figure}[ht]
\centering
\includegraphics[width=\textwidth]{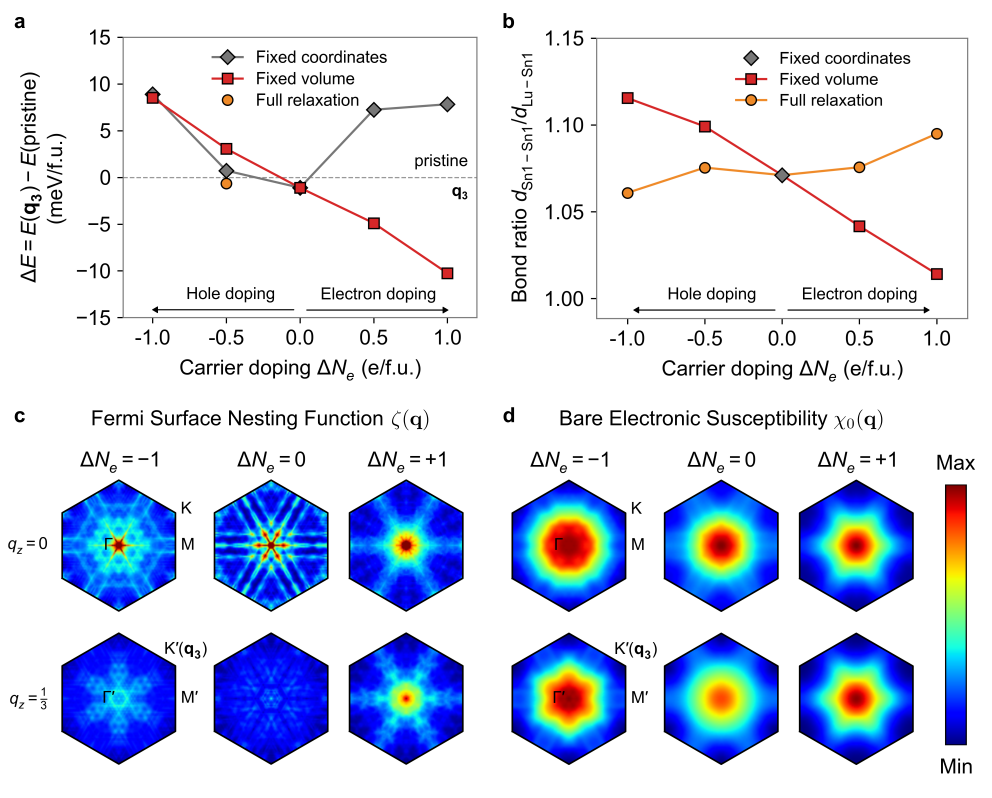}
\caption{\textbf{Effects of carrier doping on CDW instability.} (\textbf{a}) Energy difference $\Delta E=E({\mathbf q_3})-E({\mathrm{pristine}})$ in LuNb$_6$Sn$_6$ under fixed coordinates (gray diamonds), fixed volume with relaxed internal coordinates (red squares), and full relaxation (orange circle). Negative $\Delta E$ favors the $\mathbf q_3$ CDW structure. Positive and negative $\Delta N_e$ denote electron and hole doping, respectively. The fully relaxed result is shown only at $\Delta N_e=-0.5\,e$/f.u., where the CDW distortion survives; at the other displayed nonzero doping levels, the structures relax to the pristine phase. (\textbf{b}) Bond-length ratio $d_{\mathrm{Sn1-Sn1}}/d_{\mathrm{Lu-Sn1}}$ of the pristine structure under the corresponding structural constraints. The gray diamond indicates the doping-independent ratio for the fixed-coordinate geometry. (\textbf{c}) Fermi surface nesting function $\zeta(\mathbf q)$ and (\textbf{d}) bare static electronic susceptibility $\chi_0(\mathbf q)$ at $\Delta N_e=-1$, $0$, and $+1\,e$/f.u., calculated for the pristine structures under the fixed-volume condition on the $q_z=0$ and $q_z=1/3$ planes. The colorbar range (minimum and maximum) is set independently for $\zeta(\mathbf q)$ and $\chi_0(\mathbf q)$ at each doping level, but is identical for the two $q_z$ planes.}
\label{fig:carrier_doping}
\end{figure}

To elucidate the role of electron filling in the CDW suppression found under heterovalent $X$-site substitution, we performed controlled electron- and hole-doping calculations for LuNb$_6$Sn$_6$ by introducing additional carriers without explicit $X$-site substitution (Fig.\,\ref{fig:carrier_doping}). These calculations provide a qualitative probe of filling effects and the structural changes they induce, without the additional chemical changes introduced by replacing the $X$-site element. We focus on the doping range $-1\,e\leq\Delta N_e\leq+1\,e$ per formula unit and compare the relative energy $\Delta E=E({\mathbf q_3})-E({\mathrm{pristine}})$ at the same doping level under three conditions: (i) fixed coordinates, with both lattice parameters and atomic coordinates retained at their respective undoped equilibrium values; (ii) fixed volume, with internal atomic coordinates relaxed while retaining the undoped equilibrium volume; and (iii) full relaxation of both lattice parameters and atomic coordinates.

The fixed-coordinate calculations yield positive $\Delta E$ at the nonzero doping levels for both electron and hole doping (Fig.\,\ref{fig:carrier_doping}\textbf{a}). Changing electron filling alone can therefore energetically destabilize the $\mathbf q_3$ CDW without atomic rearrangement, demonstrating a direct electronic contribution to CDW suppression. When internal atomic coordinates are relaxed at fixed volume, hole doping continues to destabilize the $\mathbf q_3$ CDW, whereas electron doping progressively stabilizes it, contrasting with the suppression found upon Sn-to-Sb substitution.  Allowing the lattice parameters to relax as well, however, suppresses the $\mathbf q_3$ distortion at all sampled nonzero doping levels except $\Delta N_e=-0.5\,e$/f.u., where it remains energetically favored over the pristine structure. At the other sampled nonzero doping levels, the structures return to the pristine phase. The resulting suppression trend is qualitatively consistent with that found under heterovalent $X$-site substitution. Thus, the final CDW stability depends on the combined effects of electron filling, internal atomic displacements, and changes in the lattice parameters.

The bond-ratio analysis in Fig.\,\ref{fig:carrier_doping}\textbf{b} provides further insight into the limitations of the structural descriptor for the $X$-site series discussed above (Fig.\,\ref{fig:xsiteplots}\textbf{e}). When the atomic coordinates are fixed, the ratio $d_{\mathrm{Sn1-Sn1}}/d_{\mathrm{Lu-Sn1}}$ remains unchanged, even though changes in electron filling alter the relative stability of the CDW. At fixed volume, electron doping decreases this ratio while making the $\mathbf q_3$ structure more favorable energetically, opposite to the correlation established across the $A$-site series. With full relaxation, the ratio at $\Delta N_e=+1\,e$/f.u. exceeds its undoped value even though the CDW distortion disappears. These results show that the relation between the trimer geometry and CDW stability depends on electron filling, providing insight into why the structural descriptor established for the $A$-site series does not transfer directly to heterovalent $X$-site substitution.

To further examine the electronic contribution to the CDW instability, we calculated the Fermi surface nesting (FSN) function $\zeta(\mathbf q)$ and the bare electronic susceptibility $\chi_0(\mathbf q)$ (see Methods for definitions). Both quantities were evaluated at $\Delta N_e=-1$, $0$, and $+1\,e$/f.u. for the pristine structures (Figs.\,\ref{fig:carrier_doping}\textbf{c} and \ref{fig:carrier_doping}\textbf{d}). We compare their momentum dependence on the $q_z=0$ plane and the $q_z=1/3$ plane containing the $\mathbf q_3$ ordering vector. Although doping modifies the momentum dependence of $\zeta(\mathbf q)$ and $\chi_0(\mathbf q)$, neither exhibits a pronounced enhancement at $\mathbf q_3$ for any of the three fillings, excluding a simple FSN-driven mechanism for the $\mathbf q_3$ CDW.

These controlled calculations reveal how electron filling affects CDW stability both directly and through the structural changes it induces. The pronounced effects of structural relaxation, together with the absence of a pronounced FSN or susceptibility enhancement at $\mathbf q_3$, highlight the importance of lattice degrees of freedom alongside the direct electronic contribution. This picture is consistent with a CDW mechanism involving electron-phonon coupling, whose role has been emphasized for the $\mathbf q_3$ CDW in undoped ScV$_6$Sn$_6$\,\cite{cao_competing_2023,hu_phonon_2024}. Overall, our results point to intertwined electronic and lattice contributions beyond a simple FSN-driven picture, in which both the electronic states near the Fermi level and lattice dynamics play important roles.

\section{Conclusions}

To summarize, we have demonstrated a rich landscape of competing CDW orders in \ce{$A$Nb6$X$6}, highlighting the distinct roles of $A$-site and $X$-site substitutions. Our theoretical results are in quantitative agreement with available experiments. Within the $A$Nb$_6$Sn$_6$ series, these findings suggest that $A$-site substitution tunes the trimer bond-length ratio $d_{\mathrm{Sn1-Sn1}}/d_{A\text{--}\mathrm{Sn1}}$ through chemical pressure, with larger ratios favoring CDW formation. For $X$-site modifications, chemical size should be considered together with changes in local bonding and, for heterovalent substitutions, electron filling. These combined effects give rise to a more diverse set of competing CDW instabilities.
The phase diagrams provide a practical route to manipulate the competition among various CDW orders, revealing the intriguing interplay between in-plane and out-of-plane CDW correlations.
Together, these results provide guidelines for exploring and controlling CDW instabilities in experimentally accessible Nb-based 166 hosts.
The underlying principles established here are expected to be applicable to the broader \ce{$A$$M$6$X$6} family, including those with partial doping at the $A$ and $X$ sites, as well as V-based $A$V$_6X_6$ compounds, stimulating further theoretical and experimental studies. More broadly, this family provides a platform to investigate competing CDW orders and their connections to emergent quantum phases, including nematicity and possible time-reversal symmetry breaking, as reported in \ce{ScV6Sn6}\,\cite{Guguchia2023,Jiang2024,Farhang2025}.

\section{Methods}

{\em Electronic structure calculations. -}
Density-functional theory calculations were performed using the Vienna Ab initio Simulation Package (VASP)\,\cite{VASP1,VASP2}, implementing the projector-augmented wave (PAW) method\,\cite{PAW}. We employed PAW pseudopotentials including semi-core states when available, as previously shown to be crucial in accurately determining the energetics of the $\mathbf{q}_3$ CDW ground state in \ce{ScV6Sn6}\,\cite{Wang2024}. Specifically, semi-core $s$ and $p$ states were treated as valence for \ce{Nb}, \ce{Sc}, and \ce{Y}, while semi-core $d$ states were included in the valence for the $X$-site elements, \ce{Ga}, \ce{Ge}, \ce{As}, \ce{In}, \ce{Sn}, and \ce{Pb}.  
%semi-core $s$ and $p$ states were treated as valence for Sc and Y
%Nb atom: valence configuration of $4s^2 4p^6 4d^4 5s^1$. 
%Lu with 25 valence electrons ($4f^{14} 5s^2 5p^6 5d^1 6s^2$), 
%Sn d electrons in the valence (14 electrons, $4d^{10} 5s^2 5p^2$ ). 
For the lanthanide $A$-site elements, we employed pseudopotentials with frozen-core $f$ electrons (corresponding to the $Ln\_3$ pseudopotentials in VASP), with the exception of \ce{La} and \ce{Lu}. This choice is motivated by the fact that lanthanide elements typically exhibit partially filled and strongly localized $f$ orbitals, which are poorly described within the standard DFT. As a result, explicit inclusion of $f$ electrons in the valence can lead to numerical instabilities and, in some cases, artificial magnetic ground states unless additional corrections such as a Hubbard $U$ are properly introduced. However, the use of such corrections complicates systematic comparisons across different elements. By treating the $f$ electrons as part of the core, we avoid these issues while retaining a consistent computational framework. For La and Lu, whose $f$ orbitals are essentially empty or fully filled, respectively, these complications are negligible, and thus they are included in the valence. This choice of pseudopotentials is further supported by the excellent quantitative agreement of the calculated structural parameters with experimental data, as presented in the main text.
We approximated the exchange correlation functional with the generalized-gradient approximation PBEsol\,\cite{PBEsol} in the calculations reported in the main text. For comparison, we also performed calculations using the PBE\,\cite{PBE} exchange-correlation functional (see Supplementary Notes 5 and 6). We used a kinetic energy cutoff for the plane wave basis of $500$\,eV (400\,eV for phase diagram calculations, with convergence verified) and a Methfessel-Paxton smearing of $0.1$\,eV. We used $\Gamma$-centered $\mathbf{k}$-point grids with a \textbf{k}-spacing of $0.09$\AA$^{-1}$. All the structures were optimized until the forces were below $0.005$\,eV/\AA. Carrier doping was modeled by varying the total electron number, with a uniform compensating background charge maintaining overall charge neutrality.

{\em Harmonic phonon calculations. -}
We performed harmonic phonon calculations using the finite displacement method in conjunction with nondiagonal supercells\,\cite{nondiagonal_supercells,phonon_review}.
The dynamical matrices were calculated on a coarse $\mathbf{q}$ grid of size $3\times3\times6$, and subsequently interpolated to finer grids to construct the phonon dispersions. 
For ScNb$_6$Sn$_6$, a denser
$6\times6\times6$ $\mathbf{q}$-point grid was used
to calculate the phonon dispersion shown in
Fig.\,2\textbf{c}.

{\em CDW structure search and identification of CDW order. -}
In this work, we consider CDW structures characterized by periodic atomic displacements at finite ordering wave vectors ($\mathbf q \neq 0$), which break the translational symmetry of the pristine structure. Candidate CDW structures were constructed from imaginary phonon modes and low-frequency soft modes in the lowest phonon branch of the pristine $P6/mmm$ structure at relevant high-symmetry wave vectors. The corresponding phonon eigenvectors were used to generate atomic displacements in commensurate supercells, which were subsequently fully relaxed using DFT. 
The $\mathbf q_3$, $\mathbf q_2$, $\mathbf L$, and $\mathbf M$ CDW structures were relaxed using $\sqrt{3}\times\sqrt{3}\times3$ (9 f.u.), $\sqrt{3}\times\sqrt{3}\times2$ (6 f.u.), $2\times1\times2$ (4 f.u.), and $2\times1\times1$ (2 f.u.) supercells of the pristine $P6/mmm$ structure, respectively.
CDW order was identified when the relaxed structure retained a finite-wave-vector distortion and exhibited a lower total energy than the corresponding pristine structure.

To further examine possible CDW configurations beyond those obtained from individual phonon eigenvectors, we performed additional symmetry-based structure searches using ISOTROPY\,\cite{ISOTROPY}, following approaches employed in previous studies of CDW orders in kagome metals\,\cite{Subedi2022,Subedi2024}. For each investigated irreducible representation, we considered symmetry-distinct order-parameter directions and their corresponding isotropy subgroups, followed by full DFT structural relaxation (see Supplementary Note~7 for details).

Because the energy differences among the competing structures are relatively small, we evaluated each relative energy using a corresponding pristine supercell to ensure a consistent and converged comparison. For each CDW structure, a pristine reference with the same supercell periodicity and orientation was constructed by applying the corresponding supercell transformation to the fully relaxed $P6/mmm$ parent structure. The CDW and its corresponding pristine supercell were calculated using the same $k$-point mesh and computational parameters, and all energies were normalized per formula unit. This paired-supercell procedure minimizes numerical errors associated with Brillouin-zone sampling when comparing structures of different cell sizes and shapes (see Supplementary Note~6 for convergence tests).

{\em Fermi surface nesting function and bare electronic susceptibility. -} The Fermi surface nesting (FSN) function $\zeta(\mathbf q)$ and bare electronic susceptibility $\chi_0(\mathbf q)$ were evaluated within the constant-matrix-element approximation as
\begin{equation}
\zeta(\mathbf q)=\frac{1}{N_k}\sum_{nm\mathbf k}\delta(\varepsilon_{n\mathbf k}-E_{\mathrm F})\delta(\varepsilon_{m\mathbf k+\mathbf q}-E_{\mathrm F}),
\label{eq:fsn}
\end{equation}
\begin{equation}
\chi_0(\mathbf q)=-\frac{1}{N_k}\sum_{nm\mathbf k}\frac{f(\varepsilon_{m\mathbf k+\mathbf q})-f(\varepsilon_{n\mathbf k})}{\varepsilon_{m\mathbf k+\mathbf q}-\varepsilon_{n\mathbf k}},
\label{eq:static_susceptibility}
\end{equation}
where $n$ and $m$ are band indices, $\varepsilon_{n\mathbf k}$ is the corresponding energy eigenvalue at wavevector $\mathbf k$, and $E_{\mathrm F}$ is the Fermi energy. The Fermi-Dirac distribution is given by $f(\varepsilon)=[1+\exp(\beta(\varepsilon-E_{\mathrm F}))]^{-1}$, with $\beta=100\,\mathrm{eV}^{-1}$ used. Here, $\chi_0(\mathbf q)$ denotes the real part of the bare electronic susceptibility in the static limit. The calculations were performed using a $\mathbf k$-point spacing of $0.018\,\text{\AA}^{-1}$.

\section{Supporting Information}
Electronic band structures, density of states, and harmonic phonon dispersions for the $A$-site \ce{$A$Nb6Sn6} and $X$-site \ce{LuNb6$X$6} series; lattice-parameter dependence of phonon soft modes; CDW phase diagram for \ce{YbNb6Sn6}; comparison of exchange-correlation functionals and convergence tests; and construction, identification, and stability analysis of CDW structures.

\section{Acknowledgments}
\begin{acknowledgments}
%K.W., B.M., and S.-W.K. are supported by a UKRI Future Leaders Fellowship [MR/V023926/1]. 
This work was supported by the research fund of Hanyang University (HY-202600000001189), by the Nano \& Material Technology Development Program through the National Research Foundation of Korea (NRF), funded by Ministry of Science and ICT (No. RS-2026-25593133), and was also supported by Korea Institute for Advancement of Technology (KIAT) grant funded by the Korea Government (MOTIE) (RS-2024-00410066, HRD Program for Industrial Innovation).
S.-W.K. acknowledges support from a Leverhulme Trust Early Career Fellowship (ECF-2024-052).
K.W., B.M., and S.-W.K. acknowledge support from a UKRI Future Leaders Fellowship [MR/V023926/1]. 
The computational resources were provided by the Cambridge Tier-2 system operated by the University of Cambridge Research Computing Service and funded by EPSRC [EP/P020259/1] and by the UK National Supercomputing Service ARCHER2, for which access was obtained via the UKCP consortium and funded by EPSRC [EP/X035891/1].

%\textit{For the purpose of open access, the authors have applied a Creative Commons Attribution (CC BY) licence to any Author Accepted Manuscript version arising from this submission.}
\end{acknowledgments}

\bibliographystyle{naturemag}
\renewcommand{\bibsection}{\section*{References}}
\bibliography{ref.bib}

\AddToHook{enddocument/afterlastpage}{%
\begingroup
\setbox0=\hbox{\includegraphics[page=1]{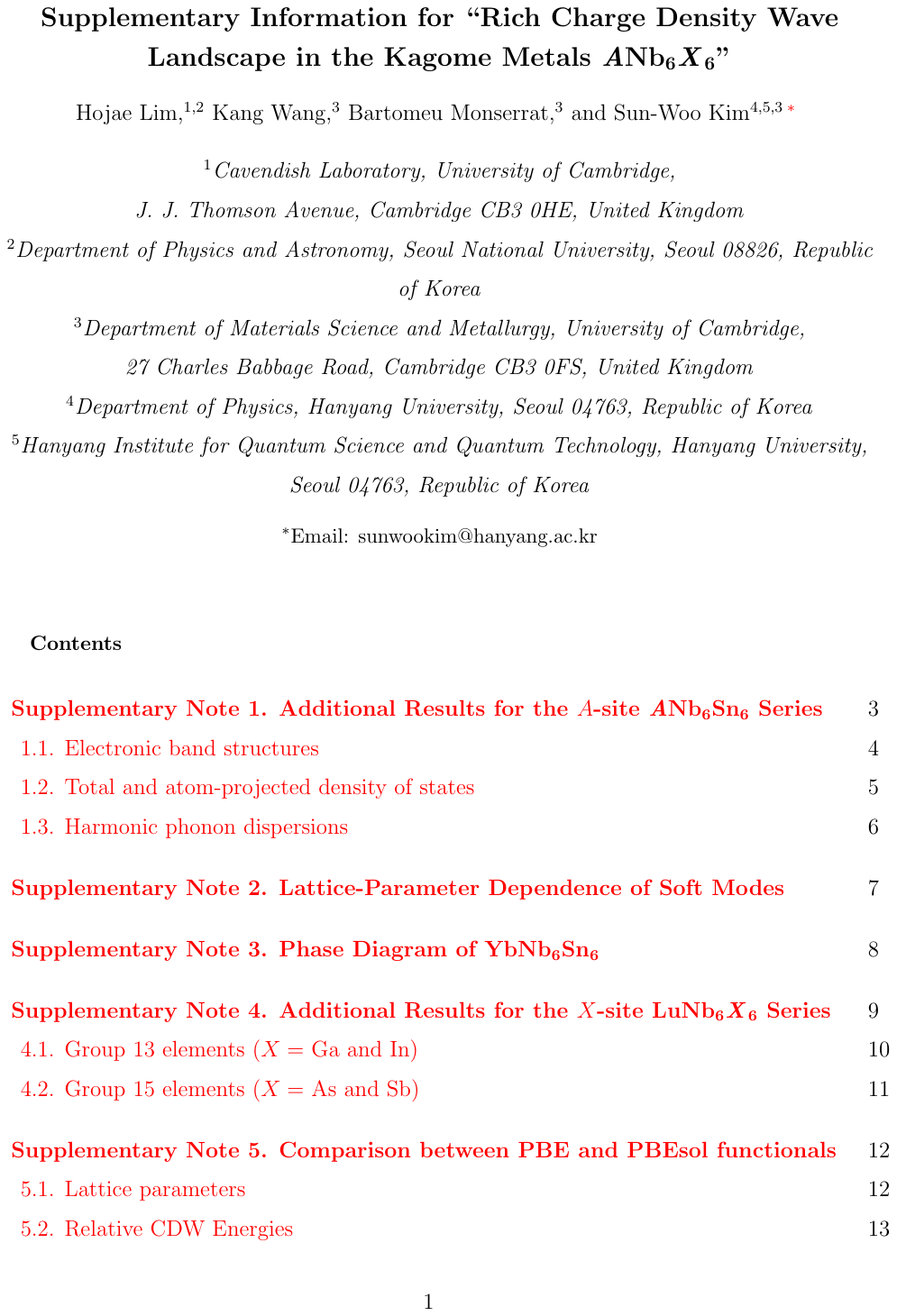}}
\pdfpagewidth=\wd0
\pdfpageheight=\dimexpr\ht0+\dp0\relax
\pdfhorigin=0pt
\pdfvorigin=0pt
\hoffset=0pt
\voffset=0pt

\newcount\sipage
\sipage=1
\loop
  \shipout\hbox{\includegraphics[page=\the\sipage]{SI.pdf}}
  \advance\sipage by 1
\ifnum\sipage<25
\repeat
\endgroup
}
\end{document}